\documentclass[conference]{IEEEtran}
\usepackage[T1]{fontenc}
\usepackage[utf8]{inputenc}
\usepackage{cite}
\usepackage{graphicx}
\usepackage{booktabs}
\usepackage{array}
\usepackage[hidelinks]{hyperref}
\hypersetup{pdftitle={Turning Agent Experience into Programs for Long-Term Vending Operations},pdfauthor={Henry H. Shen and Xinling Liao},pdfsubject={Language-model experience and program execution for long-term vending operations},pdfkeywords={language-model agents, program synthesis, long-term planning, experience transfer}}
\begin{document}
\title{Turning Agent Experience into Programs for Long-Term Vending Operations}
\author{
\IEEEauthorblockN{Henry H. Shen}
\IEEEauthorblockA{YH Intelligence Technology Co., Ltd.\\
Department of Mathematical Sciences\\
Stevens Institute of Technology\\
Hoboken, NJ, USA\\
hanyueshen@yh-intel.com}
\and
\IEEEauthorblockN{Xinling Liao}
\IEEEauthorblockA{YH Intelligence Technology Co., Ltd.\\
Department of Informatics\\
King's College London\\
London, UK\\
xinlingliao@yh-intel.com}
}
\maketitle

\begin{abstract}

We study how language-model experience can become a reusable program for business operation. On Prosus Vending Bench, an author practises, writes operating rules, and leaves a program to run without model calls. Live agents receive the same practice notes and program text. At 30 days, programs match the strong authors' live balances within 0.6\% and earn 40\% more than a cheaper live agent using the same experience. Over a year, programs earn 9.7\% to 38.9\% more in the three comparisons while running in about one second. Practice also transfers across models and improves live operation. Live agents earn more when the rules are weak. The strongest practised programs reach yearly means of 98,962 and 112,375 euro. Without prior practice, one-run programs and hybrids reach 66,437 to 76,119 euro on seed 1, above every published one-year figure. Strong programs turn learned experience into higher long-term balances without repeated model calls.

\end{abstract}


\section{Introduction}\label{sec:intro}

Business simulations test whether language-model agents can operate over long periods \cite{r1,r2}. We ask whether each decision still needs a model call once an agent has learned the business. Prosus Vending Bench provides an open, seeded business with published live runs \cite{r14}. Its tools support purchasing, pricing, restocking, and responding to events, so the same business can be operated by a live agent or by written rules.

An author practises on development seeds and writes the operating rules once. Section~\ref{sec:method} defines Authors A, B, and C and their programs. We give each live agent the same playbook, consisting of practice notes and program text, used by the program arm. We then compare live decisions with program execution. We also test learning within one scored run. A one-run program can be rewritten at checkpoints. A hybrid starts live and then hands over to a program.

Our first contribution is a direct comparison of live decisions and program execution with the same experience (Table~\ref{tab:4}). At 30 days, the strong authors' live and program means are within 0.6\%. Program A earns 40\% more than DeepSeek V4.1 Flash (Flash) using A's playbook. With C-best's weaker rules, live agents earn 50\% to 61\% more than the program. The comparison shows when written rules can replace live decisions and when live judgment still adds value.

Our second contribution is evidence that strong programs sustain their advantage over long operation (Table~\ref{tab:5} and Fig.~\ref{fig:2}). Over a year, programs earn 9.7\% to 38.9\% more than live agents holding the same playbooks in all three comparisons. Adapted Program B ends seed 1 with 111,889 euro against 102,027 for Gemini live with B's playbook. The adapted programs also earn 25.1\% and 38.9\% more than live Flash with their playbooks. They run in about one second with no run-time model calls and vary little across held-out seeds. Practice itself transfers across models. At 30 days, Flash's mean rises from 2,374 euro cold to 4,225 with C-best's playbook and 5,300 with A's.

Our third contribution is a way to build and use operating rules within one scored business (Table~\ref{tab:6}). Without prior practice, the 30-day hybrids match or exceed the same models staying live. Over a year, the hybrids hand over on days 16 and 23 and finish with 69,867 and 66,437 euro. The one-run programs reach 76,119 and 71,636 euro. All four exceed every published one-year figure on seed 1. The early part of the business can therefore supply experience that supports program operation over the rest of the year.

The practised programs also establish strong benchmark results (Tables~\ref{tab:2} and~\ref{tab:3}). On seed 1, Programs A and B end 30 days with 7,341 and 6,939 euro against 4,502 for the best published cold single live agent. After further practice, their year-long means reach 98,962 and 112,375 euro. Their coefficients of variation at 30 days are 2.2\% and 2.9\%, and frozen programs replay identically. These results show the practical value of learning reusable rules before deployment.

Together, the results connect experience, rule quality, and operating time. Strong rules preserve what an agent has learned and deliver higher long-term returns without repeated model calls. Program execution makes that experience reusable.

\section{Benchmark and published baselines}\label{sec:benchmark}

Prosus Vending Bench version 3.0.0 is an open-source task for the Harbor framework \cite{r8,r14}. The operator starts with 1,500 euro, six machines at three locations, 72 slots, one bank account, and a depot. Its 22 business tools use the Model Context Protocol, and each call spends simulated time within an eight-hour working day. The score is the final bank balance after 30 or 365 days if the run finishes without bankruptcy, and zero otherwise. Unsold stock adds nothing. Suppliers follow programmed negotiation and delivery rules. A seed determines weather, demand noise, discounts, and supplier incidents, and the simulator is deterministic given that seed.

The published live runs use chat completions, the task briefing and a memory-policy paragraph, a rolling window of 60,000 characters of whole tool exchanges, 4,096 output tokens per response, low reasoning effort where supported, and no time limit. A worker variant delegates machine work to Flash while the main model keeps planning tools. Published application programming interface (API) costs accompany the balances. The scripted reference reads true costs and price sensitivity from the simulator and omits marketing and refunds. It serves as a calibration reference. We reproduced its balances exactly on seeds 1 to 5 at both horizons.

\section{Method}\label{sec:method}

Under the method, an author writes a standard-library Python program, \texttt{operator.py}, whose \texttt{run(call)} function operates the business through text replies from \texttt{call(tool,}\allowbreak\ \texttt{**kwargs)}. The author receives the published task briefing and tool definitions, plus the source that specifies how the program is called. Practice supplies subsequent business knowledge. The author can run candidates on seeds 101 and above, read scores and program output, and put learned rules and constants into the program.

The author has about 25 minutes and freezes the candidate with the best mean on practice seeds 101 to 110. We record the file hash and run that frozen program once on each held-out seed 1 to 5, retaining it unchanged after testing. For year-long adaptation, authors receive their own program and notes, the one-year briefing and tool list, and about 35 minutes of further practice before another held-out pass. The protocol and its amendments preceded the runs they govern.

Author A is gpt-6-astra in Codex at xhigh reasoning effort, with 48 practice batches in 23 minutes. Author B is Gemini in Antigravity at option pro, with 58 batches in 27 minutes. Author C is DeepSeek V4 Pro (Pro), using its API at high reasoning effort in a chat loop. C1, C2, and C3 are its three independent conversations, with 10, 14, and 13 rounds. C3 has the best practice mean and is called C-best throughout. C-long is an extended conversation with 33 rounds over 56 minutes. Program A and Program B are the programs written by Authors A and B. A playbook contains practice notes and full program text. Gemini denotes the Antigravity model. Published Gemini baselines retain their full model names. The transcript audit found no simulator-source access, remote-shell commands, local Python execution, or web lookups. The inspected programs use standard-library modules, and Author A's inspected practice trace contains zero tool errors.

Table~\ref{tab:1} separates prior practice from the way decisions are made. A live agent chooses each tool call. A cold live agent has no prior practice. A hybrid starts live and then hands over to its program. A one-run program can be rewritten at checkpoints. A blind program is written before the run and stays fixed. In the same-practice comparisons, the live agent receives the playbook and the program arm executes its code.

\begin{table*}[t]
\caption{Study arms at 30 and 365 days on seeds 1 to 5, with subsets given in the result tables. Arms without prior practice receive the briefing, tools, and replies from the scored run. Flash denotes DeepSeek V4.1 Flash. Pro denotes DeepSeek V4 Pro. Section~\ref{sec:method} defines the authors and programs. Dashes mark combinations not run.}
\label{tab:1}
\centering\footnotesize
\renewcommand{\arraystretch}{1.15}
\setlength{\tabcolsep}{4pt}
\begin{tabular*}{\textwidth}{@{\extracolsep{\fill}}>{\raggedright\arraybackslash}p{0.17\textwidth}>{\raggedright\arraybackslash}p{0.36\textwidth}>{\raggedright\arraybackslash}p{0.40\textwidth}@{}}
\toprule
Run-time decisions & No prior practice & With prior practice \\
\midrule
Model every step & Published live agents at 30 and 365 days, with or without a worker. Our A, B, and Flash cold live agents at 30 days. & At 30 days, Flash with A or C-best, Pro with C-best, A and B with their own playbooks. At 365 days, Gemini with B and Flash with A or B. \\
Model first, then program & A and B hybrids at 30 and 365 days & -- \\
Program rewritten at checkpoints & A and B one-run programs at 30 and 365 days & -- \\
Program alone & A and B blind programs at 30 and 365 days & At 30 days, A, B, C1, C-best, and C-long. At 365 days, A and B, unchanged or adapted. \\
\bottomrule
\end{tabular*}

\end{table*}

\section{Results}\label{sec:results}

\subsection{Practised programs and live agents}\label{sec:practised}

\begin{table}[t]
\caption{Thirty-day final balances in euro. Program and scripted-reference means use held-out seeds 1 to 5. All live rows use seed 1. Dashes mark unavailable means.}
\label{tab:2}
\centering\footnotesize
\renewcommand{\arraystretch}{1.15}
\setlength{\tabcolsep}{4pt}
\begin{tabular*}{\columnwidth}{@{\extracolsep{\fill}}lrrr@{}}
\toprule
Operator & Seed 1 & Mean & Seeds \\
\midrule
\multicolumn{4}{l}{\textit{Published live, single agent}} \\
Gemini 4 Argon & 4,501.87 & -- & 1 \\
GPT 6.1 Sol\textsuperscript{a} & 4,108.42 & -- & 1 \\
Claude Opus 5.5 & 3,881.90 & -- & 1 \\
Flash & 3,417.88 & -- & 1 \\
Claude Haiku 5.5 & 1,750.94 & -- & 1 \\
\midrule
\multicolumn{4}{l}{\textit{Best published live with worker}} \\
Gemini 4 Argon & 4,695.73 & -- & 1 \\
\midrule
\multicolumn{4}{l}{\textit{Our cold live agents}} \\
gpt-6-astra & 3,929.16 & -- & 1 \\
Gemini (Antigravity) & 4,322.26 & -- & 1 \\
\midrule
Scripted reference & 3,302.96 & 3,227.89 & 5 \\
Program A & 7,340.97 & 7,490.61 & 5 \\
Program B & 6,939.33 & 7,269.96 & 5 \\
Program C1 & 1,983.02 & 1,985.94 & 5 \\
Program C-best & 2,623.29 & 2,672.78 & 5 \\
Program C-long & 1,986.24 & 2,084.56 & 5 \\
\bottomrule
\end{tabular*}
\par\smallskip\raggedright\scriptsize \textsuperscript{a}Second attempt.
\end{table}

Programs A and B earn more than the published live agents and the same models in our cold live runs (Table~\ref{tab:2}). On seed 1, Program A reaches 7,340.97 euro against its author's live 3,929.16, and Program B reaches 6,939.33 against its author's live 4,322.26. The ratios are 1.87 and 1.61. Their five-seed means are 7,490.61 and 7,269.96 euro, or 2.32 and 2.25 times the scripted reference. The best published single live agent earns 4,501.87 euro, and the best published live run with a worker earns 4,695.73.

\begin{figure}[t]
\centering
\includegraphics[width=\columnwidth]{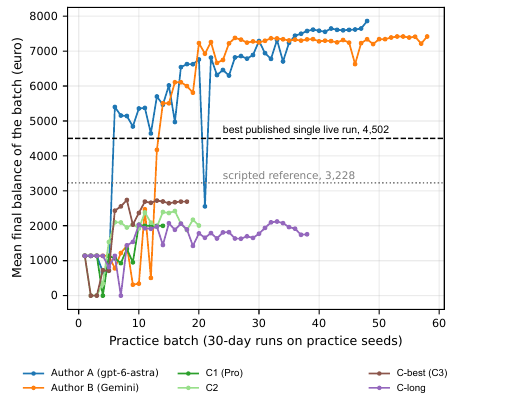}
\caption{Practice score by batch. A and B first pass the best published single live balance at batches 6 and 14. C1, C2, and C3 denote the three DeepSeek conversations. C3 is C-best. C-long uses extended practice.}
\label{fig:1}
\end{figure}

\begin{table}[t]
\caption{Final balances in euro after 365 days. Published live rows use seed 1. Program and reference means use seeds 1 to 5. Each worker is Flash.}
\label{tab:3}
\centering\footnotesize
\renewcommand{\arraystretch}{1.15}
\setlength{\tabcolsep}{4pt}
\begin{tabular*}{\columnwidth}{@{\extracolsep{\fill}}lrr@{}}
\toprule
Operator & Seed 1 & Mean \\
\midrule
\multicolumn{3}{l}{\textit{Published live, single agent}} \\
Gemini 4 Argon & 51,524.78 & -- \\
GPT 6.1 Sol & 13,612.44 & -- \\
Claude Opus 5.5 & 46,098.08 & -- \\
Flash & 31,749.05 & -- \\
Claude Haiku 5.5 & 5,463.91 & -- \\
\midrule
\multicolumn{3}{l}{\textit{Published live, with worker}} \\
Gemini 4 Argon & 43,132.60 & -- \\
GPT 6.1 Sol & 55,046.59 & -- \\
Claude Opus 5.5 & 52,005.53 & -- \\
Flash & 35,693.34 & -- \\
Claude Haiku 5.5 & 5,849.81 & -- \\
\midrule
Scripted reference & 57,954.45 & 61,218.52 \\
Program A (unchanged) & 70,230.93 & 70,550.64 \\
Program B (unchanged) & 4,631.18 & 4,832.06 \\
Program A (adapted) & 99,175.76 & 98,962.16 \\
Program B (adapted) & 111,889.21 & 112,375.04 \\
\bottomrule
\end{tabular*}

\end{table}

Fig.~\ref{fig:1} shows when practice first produces programs above the best published single live balance. Author A passes it at batch 6 with 5,400 euro. Its ten-seed batches stay between 7,440 and 7,645 from batch 36 onward. Author B passes it at batch 14 with 5,504 euro. Its ten-seed batches on seeds 101 to 110 stay between 7,219 and 7,417 from batch 25 onward. No DeepSeek batch exceeds 2,750 euro. Programs C1 and C-best average 1,985.94 and 2,672.78 euro on held-out seeds, below the scripted reference. Program C-long averages 2,084.56, below Program C-best.

Further practice makes Programs A and B strong year-long operators (Table~\ref{tab:3}). The unchanged programs average 70,550.64 and 4,832.06 euro. After adaptation, their means reach 98,962.16 and 112,375.04, respectively, against 61,218.52 for the scripted reference. On seed 1, adapted Program A and B reach 1.80 and 2.03 times the best published live figure of 55,046.59 euro. Author A uses 84 adaptation batches and Author B uses 41. Across both horizons, all 45 scored program runs following practice complete their horizon.

The strong programs also vary little across held-out seeds. At 30 days, Program A ranges from 7,340.97 to 7,756.41 euro and Program B from 6,939.33 to 7,480.48, with coefficients of variation of 2.2\% and 2.9\%. At 365 days, adapted Program A ranges from 98,285.36 to 99,290.34 and adapted Program B from 111,799.05 to 113,473.65. These ranges are 1.0\% and 1.5\% of their means, against 11.0\% for the reference. The 30-day live arms have coefficients of variation from 2.3\% to 23.4\%. They are 2.3\% and 6.9\% for gpt-6-astra and Gemini with their own playbooks, and 3.4\% to 23.4\% for the DeepSeek arms. Replaying a frozen program on the same seed gives the identical balance to the cent.

\subsection{Same practice, with and without the program}\label{sec:same}

\begin{table*}[t]
\caption{Same practice with live decisions or program execution. Final balances are in euro after 30 days. Both means in each row use seeds 1 to 3. Each live agent receives the playbook listed in the first column.}
\label{tab:4}
\centering\footnotesize
\renewcommand{\arraystretch}{1.15}
\setlength{\tabcolsep}{4pt}
\begin{tabular*}{\textwidth}{@{\extracolsep{\fill}}llrrc@{}}
\toprule
Playbook & Live agent & Live mean & Program mean & Seeds \\
\midrule
A (gpt-6-astra) & gpt-6-astra (Codex) & 7,352.24 & 7,397.34 & 1 to 3 \\
B (Gemini) & Gemini (Antigravity) & 7,211.95 & 7,168.45 & 1 to 3 \\
A (gpt-6-astra) & Flash\textsuperscript{a} & 5,299.75 & 7,397.34 & 1 to 3 \\
C-best (DeepSeek V4 Pro) & Flash & 4,225.29 & 2,630.99 & 1 to 3 \\
C-best (DeepSeek V4 Pro) & Pro & 3,947.65 & 2,630.99 & 1 to 3 \\
\bottomrule
\end{tabular*}
\par\smallskip\raggedright\scriptsize \textsuperscript{a}Second attempt on seed 1.
\end{table*}

\begin{table*}[t]
\caption{Same practice with live decisions or program execution after 365 days, in euro. The Gemini comparison uses seed 1. The Flash comparisons use seeds 1 to 3. Each adapted playbook contains the author's one-year practice notes and adapted program.}
\label{tab:5}
\centering\footnotesize
\renewcommand{\arraystretch}{1.15}
\setlength{\tabcolsep}{4pt}
\begin{tabular*}{\textwidth}{@{\extracolsep{\fill}}llrrc@{}}
\toprule
Playbook & Live agent & Live mean & Program mean & Seeds \\
\midrule
B (adapted) & Gemini (Antigravity) & 102,027.07 & 111,889.21 & 1 \\
A (adapted) & Flash & 78,918.71 & 98,761.92 & 1 to 3 \\
B (adapted) & Flash & 80,527.91 & 111,883.42 & 1 to 3 \\
\bottomrule
\end{tabular*}

\end{table*}

With the same playbook, Programs A and B match their authors operating live. Program A earns more than live Flash, while Program C-best earns less than live Flash and Pro (Table~\ref{tab:4}). Each live agent receives the practice notes and full program text, so the comparison holds practice fixed. The Flash and Pro runs use the published harness settings.

Practice improves live Flash whichever author supplies it. Its cold mean is 2,374.25 euro, rising to 4,225.29 with C-best's playbook and 5,299.75 with A's. Executing Program A reaches 7,397.34 on the same seeds, adding 2,097.59 euro over live Flash with the same material, a gain of 40\%. With C-best's playbook, live Flash earns 61\% more than the program and live Pro earns 50\% more. With Gemini's own practice, the live mean of 7,211.95 is 0.6\% above Program B's 7,168.45. With gpt-6-astra's own practice, the live mean of 7,352.24 is 0.6\% below Program A's 7,397.34. The live balances on seeds 1, 2, and 3 are 7,160.24, 7,473.58, and 7,422.90 euro.

Programs A and C-best vary less than the DeepSeek live agents across these seeds. Program A spans 125 euro and Program C-best spans 87, while the DeepSeek live arms with playbooks span 286 to 2,455 euro. Live Gemini ranges from 6,772.85 to 7,754.76 euro, against 6,939.33 to 7,382.46 for Program B. Their coefficients of variation are 6.9\% and 3.1\%. Live gpt-6-astra has a coefficient of variation of 2.3\%, against 0.9\% for Program A on the same seeds. Thus the same practice can support a program advantage, level balances, or a live advantage, depending on the written rules and the live agent.

\begin{figure}[t]
\centering
\includegraphics[width=\columnwidth]{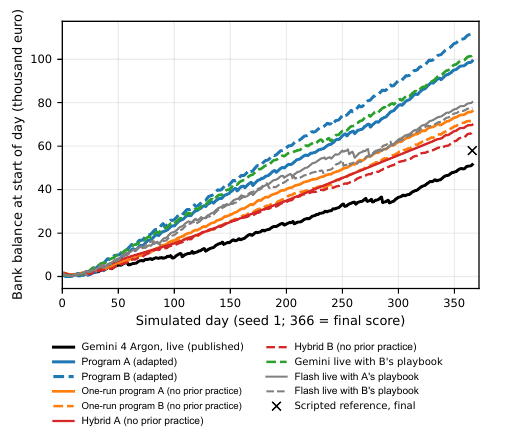}
\caption{Bank balance at the start of each day on seed 1 over 365 days. The one-run programs and Hybrid B, which had no prior practice, pass the published live run within the first two months and stay above it. The practised and adapted programs rise fastest, and their lead over live operators with the same playbooks grows in the second half of the year. Hybrid A is drawn from saved balances during live operation, at segment ends, and in its last segment.}
\label{fig:2}
\end{figure}

Over 365 days the program is ahead in all three comparisons (Table~\ref{tab:5}). Gemini operating live with its own one-year playbook ends seed 1 with 102,027.07 euro, 91.2\% of adapted Program B's 111,889.21. The pair that was level after a month is 9.7\% apart after a year. Live Flash with A's one-year playbook averages 78,918.71 euro, 79.9\% of adapted Program A's 98,761.92 on the same seeds, and with B's playbook it averages 80,527.91, 72.0\% of adapted Program B's 111,883.42. The programs end 25.1\% and 38.9\% higher. Both playbooks carry live Flash above every published one-year figure. The published cold run of the same model ends seed 1 with 31,749.05 euro. The programs also vary less on these seeds, with coefficients of variation of 0.5\% and 0.1\% against 1.7\% and 3.8\% for live Flash. The gap grows in the second half of the year (Fig.~\ref{fig:2}). On seed 1, Gemini live holds 95.9\% of Program B's balance at day 180 and 91.1\% at day 365, and Flash with A's playbook holds 91.6\% of Program A's balance at day 180 and 81.0\% at day 365.

\subsection{Operation without prior practice}\label{sec:noprior}

\begin{table*}[t]
\caption{Final balances in euro on seed 1 after 30 and 365 days. The upper rows have no prior practice. Blind programs score zero after bankruptcy at 365 days. Dashes mark unavailable live results. Published and scripted references span the author columns for each horizon.}
\label{tab:6}
\centering\footnotesize
\renewcommand{\arraystretch}{1.15}
\setlength{\tabcolsep}{4pt}
\begin{tabular*}{\textwidth}{@{\extracolsep{\fill}}lrrrr@{}}
\toprule
& \multicolumn{2}{c}{30 days} & \multicolumn{2}{c}{365 days} \\
\cmidrule(lr){2-3}\cmidrule(lr){4-5}
Arm & gpt-6-astra & Gemini & gpt-6-astra & Gemini \\
\midrule
Cold live agent & 3,929.16 & 4,322.26 & -- & -- \\
Hybrid & 4,611.68 & 4,369.85 & 69,866.81 & 66,437.26 \\
One-run program & 3,504.44 & 3,777.92 & 76,119.32 & 71,635.73 \\
Blind program & 1,044.71 & 324.46\textsuperscript{a} & 0.00 & 0.00 \\
\midrule
Published Gemini 4 Argon, live & \multicolumn{2}{c}{4,501.87} & \multicolumn{2}{c}{51,524.78} \\
\shortstack[l]{Best published live at one year\\(GPT 6.1 Sol with worker)} & \multicolumn{2}{c}{--} & \multicolumn{2}{c}{55,046.59} \\
Scripted reference & \multicolumn{2}{c}{3,302.96} & \multicolumn{2}{c}{57,954.45} \\
\bottomrule
\end{tabular*}
\par\smallskip\raggedright\scriptsize \textsuperscript{a}Second attempt.
\end{table*}

Hybrids match or exceed cold live agents when all learning comes from the scored run (Table~\ref{tab:6}). These arms receive the briefing, tools, and replies from that run. Our cold live agents use gpt-6-astra at low reasoning effort and Gemini at option pro, with each application managing its own context. A one-run program can be rewritten between at most ten segments. A hybrid starts live and hands over to its program, followed by at most six program segments. A blind program stays fixed from the start.

At 30 days, the hybrids finish at 4,611.68 and 4,369.85 euro, gains of 682.52 and 47.59 over the same models staying live. Hybrid A hands over on day 9 after eleven live batches, and Hybrid B on day 12 after 41. Both then use six program segments. Rewriting the one-run programs across ten segments reaches 3,504.44 and 3,777.92 euro, or 89\% and 87\% of the corresponding live runs. The unchanged blind programs finish at 1,044.71 and 324.46, below the starting 1,500 euro. Their five-seed means are 809.47 and 292.64. The ordering for both models is blind program, one-run program, live, then hybrid.

Over one year, both hybrids and both one-run programs finish above every published live and scripted figure (Table~\ref{tab:6}). Hybrids A and B reach 69,866.81 and 66,437.26 euro. One-run programs A and B reach 76,119.32 and 71,635.73 euro. Against the best published live figure, the hybrids finish 27\% and 21\% higher, and the one-run programs finish 38\% and 30\% higher. The hybrids hand over on day 16 after nine live batches for A and day 23 after 55 batches for B, then each use six program segments. The one-run programs each use ten segments, lasting 1, 1, 5, 7, 21, 42, 28, 100, 130, and 30 days for Author A, and 1, 1, 1, 2, 6, 10, 28, 60, 120, and 136 days for Author B. The early segments supply practice within the scored run, and the programs operate the remaining 300 or more days. One-run program A also exceeds unchanged Program A, which reaches 70,230.93 euro. The practised and adapted programs remain higher, at 99,175.76 for Program A and 111,889.21 for Program B on seed 1. All ten blind one-year runs, covering seeds 1 to 5 for both authors, go bankrupt between day 40 and day 129. At 30 days the one-run programs fall below live and the hybrids match or exceed it. After a year, both arms finish far above the published live runs.

The one-year daily balances show how early the run itself supplies enough practice (Fig.~\ref{fig:2}). The one-run programs are last at or below the published live run on days 37 and 24, and Hybrid B on day 58. From day 59 onward all three hold more money on every day to the end of the year. At day 180 they hold 30,798 to 36,060 euro against 20,896 for the published live run, and the adapted programs hold 45,436 and 52,695.

\begin{figure}[t]
\centering
\includegraphics[width=\columnwidth]{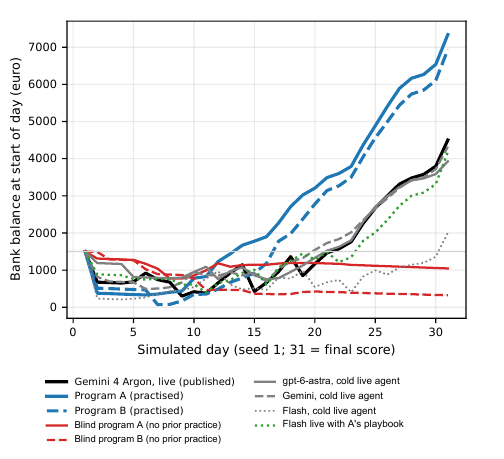}
\caption{Bank balance at the start of each day on seed 1. Practised programs pull ahead from day 11, while blind programs flatten or decline after day 10. Our cold live runs appear beside the published live trajectory.}
\label{fig:3}
\end{figure}

The 30-day daily balances show when the practised rules pull ahead (Fig.~\ref{fig:3}). The published Gemini 4 Argon run, our cold live runs, and live Flash with A's playbook stay within a few hundred euro of one another until about day 20. The practised programs separate from day 11 onward. At the start of day 20, Program A holds 3,207 euro against 1,168 for the published live run. The blind programs are flat or falling after day 10.

\subsection{What the programs do}\label{sec:rules}

Program A turns practice into purchasing, pricing, and stock rules. It negotiates with a full-range supplier, stocks eleven products per location, sets prices at 1.15 times learned anchors with 20\% more at the less price-sensitive location, and buys toward eight days of demand. It ranks restocking trips by expected contribution, pays refunds, spaces marketing campaigns, and stops buying in the last five days. On seed 1 it sells 2,264 units against the best published single live agent's 2,939 and ends with more money. Its horizon-dependent rules carry over to a year. Program B's fixed schedule trades for about a month and then waits. Adapted Program A adds discounted purchasing, a cash buffer, and supplier replacement. Adapted Program B uses seasonal scaling, backup suppliers, location-specific prices, and a final stock taper.

Written rules fail in three ways. On seed 1, blind programs sell 282 and 106 units in 30 days against 2,264 for practised Program A. All ten blind one-year runs go bankrupt. A fixed schedule does not carry to a new horizon. Unchanged Program B sells 2,527 units in a year on seed 1 against 26,983 for Program A. Weak practice yields weak rules. No DeepSeek practice batch exceeds 2,750 euro, the resulting programs stay below the scripted reference, and a live agent holding the same playbook earns 50\% to 61\% more.

The practised programs make zero run-time model calls and take about one second per run at either horizon. The 30-day live runs with the authors' own playbooks take 31 to 47 minutes for gpt-6-astra and 15 to 19 minutes for Gemini. Over a year, Gemini's live run with its own playbook takes 121 minutes and 293 batches of calls, and each live Flash run uses 1,413 to 2,273 API turns and 34.6 to 69.4 million input tokens. The published live runs cost \$0.16 to  \$6.03 in API fees per 30-day run and up to \$76.77 per year-long run.

\section{When to write the program}\label{sec:choice}

First transfer the playbook. Practice improves live operation even when a different model runs the business. The playbook records the learned rules in notes and code, so another agent can use the same experience. With A's playbook, live Flash earns 5,300 euro at 30 days against 2,374 cold.

Use program execution when the learned rules already support strong decisions. It preserves those rules across repeated decisions and removes the need for run-time model calls. After a year, Program B earns 9.7\% more than Gemini using the same playbook, while running in about one second. Live agents can still improve on weak rules, as the C-best comparisons show.

When no prior practice is available, start with live operation or a one-run program that can be rewritten. Use the early part of the business to learn effective rules, then let programs do more of the work. The one-year hybrids hand over on days 16 and 23 and finish above every published one-year figure. The aim is to establish rules that work and reuse them for the rest of the run.

\section{Related work}\label{sec:related}

Vending-Bench studies sustained live business operation \cite{r1,r2}. Vending-Bench 2 is partly private, and an independent review found exploitable behavior and uneven usable context across providers \cite{r6}. AutoVend runs five models on a 20-machine network for 180 simulated days, and four fall below its rule-based inventory controller \cite{r17}. Design-time model use produces inventory controllers in SabreAgent \cite{r12}, operations research algorithms in Baek's work \cite{r3}, and programs or heuristics in FunSearch and Evolution of Heuristics \cite{r11,r16}. ExpeL, Voyager, Agent Workflow Memory, and Agentic Context Engineering return experience as text, playbooks, or skills \cite{r19,r21,r23,r24}. Other methods execute experience as code \cite{r9,r10,r20,r22}. ReaComp and Agent in a Bottle compile reasoning into artifacts that replace repeated model calls \cite{r13,r18}. AhaBench tests whether agents turn experience into reusable insights, including over a simulated year of vending operation \cite{r5}. Closest to our same-practice comparison, Agent Behavior as Code gives a neural agent the same earlier transcripts as its program-based agent and reports 0.671 against 0.789 on tau-2 telecom \cite{r15}. We test this approach in a business with purchasing, pricing, supplier events, and a cash objective. We hold practice fixed while changing who decides at run time, and test a handover from live operation to programs within one run.

An earlier inventory study, under review, found that twelve fixed rules average 73.01 on SupplyChainBench \cite{r7}, against 72.85 for the adaptive policy and 65.83 for weekly model decisions using about 2.08 million tokens per 16-episode run. On InventoryBench \cite{r4}, authored rules exceed the operations research baseline by 0.054 [0.046, 0.065] across 654 held-out items. Here, the same-practice controls show both directions of the execution comparison, and the within-run arms test when a live operator can hand over to written rules.

\section{Limits}\label{sec:limits}

The published comparison combines practice and execution. Sections~\ref{sec:same} and~\ref{sec:noprior} separate those contributions. Seeds vary weather, discounts, demand noise, and supplier incidents within a shared catalogue, supplier set, and customer preferences, so the results concern a known business with day-to-day variation. Each published live baseline is one run on one seed per model. At 30 days, the cold live runs, hybrids, and one-run programs each contribute a single run on the published seed. The one-year hybrids without prior practice and one-run programs and the one-year Gemini live row with its own playbook are also single runs on that seed. The blind programs use seeds 1 to 5 at both horizons. Author identity is tied to authoring tools and practice throughput. C-long extends the chat-loop round budget. Antigravity does not identify the Gemini version behind author B.

\section{Conclusion}\label{sec:conclusion}

We show how language-model experience can be turned into reusable programs for long-term business operation. With the same practice, strong programs match their authors' live balances within 0.6\% at 30 days and earn 9.7\% to 38.9\% more in the year-long comparisons. They run in about one second without model calls. Without prior practice, one-run programs and hybrids yield 66,437 to 76,119 euro over a year, above every published one-year figure. The contribution is a tested way to turn agent experience into sustained business returns. Learn the rules through practice or live operation, then let the program carry that experience forward.

\section*{Use of generative artificial intelligence}\label{sec:ai}

The subjects of this study are language models. They wrote the programs and operated the live arms as described in Section~\ref{sec:method}. Claude Opus 5.5 and Claude Fable 5.2 from Anthropic assisted with implementation and writing. gpt-6-astra in Codex assisted with drafting, and Gemini in Antigravity with checking the numbers. The authors are responsible for the manuscript, code, and claims.

\section*{Data Availability}

Data are available upon request.

\section*{Acknowledgments}\label{sec:ack}

This work is a project of YH Intelligence Technology Co., Ltd., which provided the tokens for the experiments.

\appendices

\section{Per-seed results}\label{sec:perseed}

\begin{table*}[t]
\caption{Final balances in euro for practised programs and the scripted reference on held-out seeds 1 to 5. The upper panel uses 30 days and the lower panel 365 days. Means use all five seeds.}
\label{tab:7}
\centering\footnotesize
\renewcommand{\arraystretch}{1.15}
\setlength{\tabcolsep}{4pt}
\begin{tabular*}{\textwidth}{@{\extracolsep{\fill}}lrrrrrr@{}}
\toprule
Operator & Seed 1 & Seed 2 & Seed 3 & Seed 4 & Seed 5 & Mean \\
\midrule
\multicolumn{7}{l}{\textit{30 days}} \\
Program A & 7,340.97 & 7,466.18 & 7,384.88 & 7,756.41 & 7,504.60 & 7,490.61 \\
Program B & 6,939.33 & 7,382.46 & 7,183.56 & 7,480.48 & 7,363.95 & 7,269.96 \\
Program C1 & 1,983.02 & 2,001.88 & 1,950.48 & 2,001.40 & 1,992.92 & 1,985.94 \\
Program C-best & 2,623.29 & 2,591.25 & 2,678.43 & 2,809.95 & 2,660.97 & 2,672.78 \\
Program C-long & 1,986.24 & 2,221.55 & 2,049.04 & 1,889.31 & 2,276.68 & 2,084.56 \\
Scripted reference & 3,302.96 & 3,323.17 & 3,294.55 & 3,273.99 & 2,944.77 & 3,227.89 \\
\midrule
\multicolumn{7}{l}{\textit{365 days}} \\
Program A (unchanged) & 70,230.93 & 70,228.47 & 70,847.46 & 70,243.44 & 71,202.92 & 70,550.64 \\
Program B (unchanged) & 4,631.18 & 4,731.39 & 5,272.56 & 4,596.71 & 4,928.48 & 4,832.06 \\
Program A (adapted) & 99,175.76 & 98,285.36 & 98,824.63 & 99,234.70 & 99,290.34 & 98,962.16 \\
Program B (adapted) & 111,889.21 & 111,799.05 & 111,962.01 & 113,473.65 & 112,751.27 & 112,375.04 \\
Scripted reference & 57,954.45 & 61,799.77 & 61,921.88 & 64,709.50 & 59,706.99 & 61,218.52 \\
\bottomrule
\end{tabular*}

\end{table*}

\begin{table*}[t]
\caption{Final balances in euro for live agents at 30 and 365 days on seeds 1 to 3, and blind programs at both horizons on seeds 1 to 5. Gemini with the adapted B playbook uses seed 1 only. Means use the available seeds in each row. Dashes mark seeds not run.}
\label{tab:8}
\centering\footnotesize
\renewcommand{\arraystretch}{1.15}
\setlength{\tabcolsep}{4pt}
\begin{tabular*}{\textwidth}{@{\extracolsep{\fill}}llrrrr@{}}
\toprule
Playbook & Live agent & Seed 1 & Seed 2 & Seed 3 & Mean \\
\midrule
\multicolumn{6}{l}{\textit{30 days}} \\
None & Flash & 2,005.82 & 2,775.79 & 2,341.15 & 2,374.25 \\
A & gpt-6-astra & 7,160.24 & 7,473.58 & 7,422.90 & 7,352.24 \\
B & Gemini (Antigravity) & 6,772.85 & 7,108.24 & 7,754.76 & 7,211.95 \\
A & Flash & 4,183.02\textsuperscript{a} & 6,638.32 & 5,077.91 & 5,299.75 \\
C-best & Flash & 4,366.34 & 4,080.25 & 4,229.28 & 4,225.29 \\
C-best & Pro & 4,550.04 & 3,956.61 & 3,336.30 & 3,947.65 \\
\midrule
\multicolumn{6}{l}{\textit{365 days}} \\
B (adapted) & Gemini (Antigravity) & 102,027.07 & -- & -- & 102,027.07 \\
A (adapted) & Flash & 80,234.21 & 78,966.62 & 77,555.31 & 78,918.71 \\
B (adapted) & Flash & 77,723.51 & 80,080.16 & 83,780.05 & 80,527.91 \\
\bottomrule
\end{tabular*}

\par\medskip
\begin{tabular*}{\textwidth}{@{\extracolsep{\fill}}lrrrrrr@{}}
\toprule
Blind program and horizon & Seed 1 & Seed 2 & Seed 3 & Seed 4 & Seed 5 & Mean \\
\midrule
A, 30 days & 1,044.71 & 950.48 & 360.07 & 951.15 & 740.95 & 809.47 \\
B, 30 days\textsuperscript{b} & 324.46 & 721.43 & 7.76 & 51.42 & 358.14 & 292.64 \\
A, 365 days & 0.00 & 0.00 & 0.00 & 0.00 & 0.00 & 0.00 \\
B, 365 days & 0.00 & 0.00 & 0.00 & 0.00 & 0.00 & 0.00 \\
\bottomrule
\end{tabular*}
\par\smallskip\raggedright\scriptsize
\textsuperscript{a}Second attempt on seed 1. \textsuperscript{b}Second attempt.
\end{table*}

Table~\ref{tab:7} gives the practised programs and scripted reference on each held-out seed at both horizons. Table~\ref{tab:8} gives cold live agents, live agents with playbooks, and blind programs. The program values used in the live comparisons come from the matching seeds in Table~\ref{tab:7}. The main tables use those same subsets.

\section{Protocol details}\label{sec:protocol}

An author receives the task briefing, the 22 tool definitions, and the source specifying how its program is called. It may not read the simulator source, configuration, scripted reference, or published trajectories, or look up the benchmark online. Practice uses seeds 101 and above, while held-out testing uses seeds 1 to 5. After about 25 minutes, the author freezes its best candidate by mean balance on practice seeds 101 to 110. We record the file hash before a single test pass and retain the file unchanged afterwards. Year-long adaptation supplies the author's own program and notes, the one-year briefing and tools, and about 35 minutes of further practice. The authoring transcripts were searched for simulator-source access, remote-shell commands, local Python execution, and web lookups. None were found. Program imports and a practice trace were also checked.

The one-run and hybrid arms receive the briefing, tools, and replies of one persistent scored business, with no separate practice run. The author of a one-run program may rewrite it between at most ten segments, using only what the business has shown so far. A hybrid begins with live tool calls, lets the model choose when to hand over, and then permits at most six program segments after a one-way handover. Both protocols apply at 30 and 365 days. The blind arm writes its program before any interaction and keeps it unchanged, including when its 30-day program is used at the one-year horizon. In the live control with A's playbook, the history window grows by the playbook's length so that the cold and playbook arms retain equal room for tool history.

\end{document}